\documentclass[11pt,a4paper]{article}
\usepackage[T1]{fontenc}
\usepackage[utf8]{inputenc}
\usepackage[margin=25mm]{geometry}
\usepackage{lmodern}
\usepackage{amsmath,amssymb,bm}
\usepackage{graphicx,booktabs,array}
\usepackage{siunitx}
\usepackage{microtype}
\usepackage{placeins}
\usepackage[numbers,sort&compress]{natbib}
\usepackage[font=small,labelfont=bf]{caption}
\usepackage[hidelinks]{hyperref}
\hypersetup{pdftitle={First demonstration of booster-based beam recycling for swap-out injection for ultralow-emittance light sources},pdfauthor={Zhe Duan et al.}}

\title{\Large\bfseries First demonstration of booster-based beam recycling for swap-out injection for ultralow-emittance light sources}
\author{\parbox{0.94\textwidth}{\centering\normalsize
Zhe~Duan\thanks{Contact author: \href{mailto:duanz@ihep.ac.cn}{duanz@ihep.ac.cn}},
Jinhui~Chen,
Yaoyao~Du,
Yuanyuan~Guo,
Jun~He,
Xiyang~Huang,
Daheng~Ji,
Jingyi~Li,
Fang~Liu,
Peng~Liu,
Zhi~Liu,
Xiaohan~Lu,
Yanhua~Lu,
Cai~Meng,
Yuemei~Peng,
Saike~Tian,
Guanwen~Wang,
Jiuqing~Wang,
Na~Wang,
Yuanyuan~Wei,
Gang~Xu,
Haisheng~Xu,
Yaliang~Zhao,
Ying~Zhao,
Yi~Jiao\thanks{Contact author: \href{mailto:jiaoyi@ihep.ac.cn}{jiaoyi@ihep.ac.cn}},
Weimin~Pan\thanks{Contact author: \href{mailto:panwm@ihep.ac.cn}{panwm@ihep.ac.cn}}
\\[0.8em]
\small Institute of High Energy Physics, Chinese Academy of Sciences,\\
Beijing 100049, China}}
\date{}
\begin{document}
\maketitle
\vspace{-1.5em}
\begin{center}\small
Accepted for publication in \emph{Physical Review Letters}.\\
\href{https://doi.org/10.1103/d9ds-9pr1}{doi:10.1103/d9ds-9pr1}
\quad\textbar\quad\href{https://creativecommons.org/licenses/by/4.0/}{CC BY 4.0}
\end{center}
\begingroup
\renewcommand{\thefootnote}{}
\begin{NoHyper}
\footnotetext{This author-accepted manuscript is licensed under the
Creative Commons Attribution 4.0 International license
(CC BY 4.0; \url{https://creativecommons.org/licenses/by/4.0/}).
Please credit the authors and cite Z.~Duan \textit{et al.},
``First demonstration of booster-based beam recycling for swap-out injection for ultralow-emittance light sources,''
\textit{Physical Review Letters} (accepted for publication),
\href{https://doi.org/10.1103/d9ds-9pr1}{doi:10.1103/d9ds-9pr1}.}
\end{NoHyper}
\endgroup
\begin{abstract}
The dynamic-aperture requirements of conventional off-axis accumulation can constrain further emittance reduction in fourth-generation synchrotron light sources.
On-axis swap-out injection relaxes these constraints but transfers the challenge of preparing high-charge replacement bunches to the injector complex.
We report the first experimental demonstration of booster-based beam recycling for swap-out injection,
in which the full-energy booster serves both as an accelerator and as a high-energy accumulator.
A stored bunch is extracted from the storage ring, recaptured in the booster, merged with newly accelerated charge,
damped by synchrotron radiation at high energy, and reinjected into its original storage-ring bucket.
This closes the beam-recycling cycle and enables progressive charge buildup through repeated recovery and replenishment.
Repeated operation increased the charge of a single storage-ring bunch from 2.17~nC to 11.47~nC in 13 recycling cycles
and enabled 63-bunch operation reaching a storage-ring beam current of 128~mA.
These results establish booster-based beam recycling as a viable route to high-charge swap-out injection without a dedicated accumulator ring,
supporting the development of ultralow-emittance, high-brightness synchrotron light sources.
\end{abstract}

Fourth-generation synchrotron light sources based on multi-bend achromat (MBA) lattices have enabled electron-beam emittances approaching the diffraction limit for hard X rays,
leading to orders-of-magnitude increases in brightness compared with third-generation facilities~\cite{eriksson2014_dlsr,chapman2023_fourthgen}.
This advance has transformed the capabilities of synchrotron radiation for imaging, scattering, spectroscopy, and time-resolved studies,
and has motivated a global program of new greenfield projects and upgrades of existing facilities~\cite{shin2021_newera}.

This performance, however, poses a stringent injection challenge.
In conventional off-axis injection, fresh charge is accumulated in the storage ring through repeated injection and radiation damping.
This avoids the need for the injector to deliver the full bunch charge in a single cycle, but requires sufficient dynamic aperture
to accommodate both the stored beam and the off-axis injected beam.
In ultralow-emittance MBA lattices, the pursuit of still lower emittance
generally entails stronger focusing and the associated chromaticity correction,
making it increasingly challenging to maintain sufficient dynamic aperture for injection and momentum acceptance for adequate beam lifetime~\cite{Hettel2014DLSR,Borland2014DLSR}.
Advanced lattice and injection-system optimization~\cite{Ghasem2024DiamondII,Loulergue2024SOLEILII,Streun2023SLS2,Raimondi2021ESRFEBS,RaimondiLiuzzo2023DLSR} and
low-emittance injected beams~\cite{Hara2021SPring8Linac} can enable off-axis injection, while multipole injection kickers reduce stored-beam perturbations~\cite{Ollier2023MIK}.
Nevertheless, the acceptance required for off-axis accumulation can constrain further emittance reduction.
Longitudinal injection has also been proposed to relax on-momentum dynamic-aperture requirements while retaining charge accumulation~\cite{Aiba2015LongitudinalInjection}.
In contrast, on-axis swap-out injection~\cite{Emery:2003:PAC03_TOPA014} replaces a selected stored bunch or bunch train with a
preformed one delivered onto the stored-beam orbit.
By eliminating the need for charge accumulation in the storage ring, it further relaxes injection-acceptance constraints
and allows greater freedom in emittance optimization,
but shifts the challenge of preparing high-charge replacement bunches to the injector complex.

The high bunch charges required for timing modes illustrate the scale of this challenge.
These modes provide high photon flux per X-ray pulse for time-resolved experiments,
including nuclear-resonant and single-pulse measurements~\cite{Bi2015NRIXS,SevelinRadiguet2022DynamicCompression}.
ESRF-EBS has achieved bunch charges of approximately 16 and 28~nC in its 16-bunch and 4-bunch timing modes, respectively,
through off-axis accumulation in the storage ring~\cite{Qin2025ESRFEBS}.
The High Energy Photon Source (HEPS)~\cite{jiao2018_heps_project,jiao2026_heps_commissioning} and APS-U~\cite{fornek2019_apsu_fdr} instead adopt swap-out injection,
 with 200~mA timing-mode designs requiring 63 and 48 bunches, corresponding to approximately 14.4 and 16~nC per bunch, respectively.

Preparing the full replacement-bunch charge directly in a conventional linac--booster chain is difficult:
 the linac must deliver high-charge bunches with sufficient beam quality, while capture and acceleration from the booster injection energy
 can be limited by collective effects~\cite{xu:2019:booster_instabilities}.
Repeated injection for low-energy accumulation in the booster is also hindered by weak synchrotron-radiation damping.
One approach is to use a dedicated accumulator ring.
APS-U has demonstrated bunch-by-bunch swap-out injection using a low-energy accumulator to prepare high-charge bunches before booster acceleration,
while the extracted storage-ring bunches are discarded~\cite{fornek2019_apsu_fdr,Sajaev2025IPAC,calvey:2025:napac}.
The ALS-U design instead employs a dedicated full-energy accumulator ring to recycle and replenish extracted storage-ring bunch trains for subsequent swap-out injection~\cite{steier2018_alsu_concept,Ehrlichman2021ALSU}.

\begin{figure}[!htbp]
\centering
\includegraphics[width=0.98\textwidth]{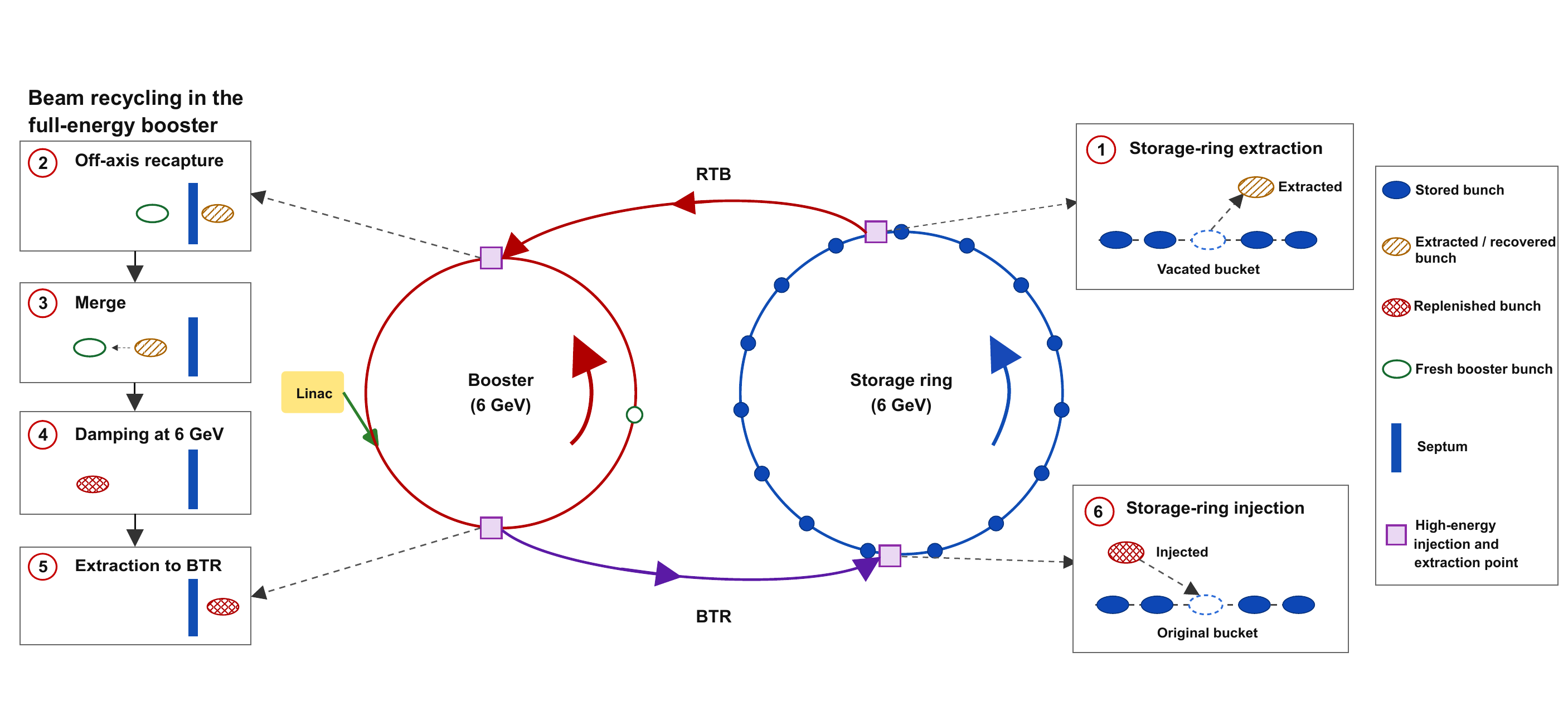}
\caption{
Architecture of the HEPS beam-recycling scheme for bunch-by-bunch swap-out injection.
A selected storage-ring bunch is extracted through the RTB line,
recaptured into the full-energy booster, merged with a freshly accelerated booster bunch,
radiation damped, and reinjected through the BTR line into the original storage-ring bucket.
One complete sequence closes the beam-recycling cycle, and repeated cycles progressively build up the storage-ring bunch charge.
}
\label{fig:layout}
\end{figure}

HEPS adopts a booster-based beam-recycling architecture in which the
full-energy booster serves both as an accelerator and as a high-energy
accumulator~\cite{DuanIPAC2018}.
This eliminates the need for a separate accumulator ring and its associated
transfer interfaces,
yielding a more compact injector architecture.
The required bunch charge is built up through repeated recycling and
replenishment, taking advantage of rapid synchrotron-radiation damping
at full energy.

This Letter reports the first experimental demonstration of
beam recycling for bunch-by-bunch
swap-out injection using a full-energy booster at HEPS.
Bunch-resolved measurements establish cycle closure; repeated recycling demonstrates single-bunch charge accumulation; and 63-bunch operation reaches a storage-ring current of 128 mA.

Figure~\ref{fig:layout} illustrates the HEPS beam-recycling
architecture and one complete recycling cycle.
The \SI{6}{GeV} HEPS storage ring has a circumference of
\SI{1360.4}{m} and a natural emittance of
34.8~pm$\cdot$rad~\cite{jiao2020_heps_lattice}.
The HEPS injector comprises a \SI{500}{MeV}
linac~\cite{meng2020_heps_linac}, a full-energy
\SI{6}{GeV} booster~\cite{peng2020_heps_booster}, and
the ring-to-booster (RTB) and booster-to-ring (BTR) transfer lines
connecting the booster and storage ring~\cite{guo2020_heps_transfer}.
In each cycle, a fresh bunch is first injected from the linac
and accelerated to \SI{6}{GeV} in the booster.
A selected storage-ring bunch is then extracted through the RTB line,
recaptured into the booster RF bucket occupied by the freshly
accelerated bunch, and merged with it.
After radiation damping at full energy, the accumulated bunch is
extracted through the BTR line and reinjected into the original
storage-ring bucket.

Realizing this closed cycle requires bunch-selective extraction and
reinjection, same-bucket return, high-energy recapture, and sufficient
radiation damping.
Bunch-selective extraction and reinjection in the storage ring employ DC Lambertson septa for beam separation and vertical stripline kickers with pulse durations below \SI{12}{ns}~\cite{chen:2019:heps_kicker}.
Returning the recycled bunch to its original storage-ring RF bucket
requires precise synchronization of the two rings and transfer paths.
The RF systems of both rings are synchronized to the \SI{166.6}{MHz}
master clock of the event-based timing system~\cite{liu:2021:heps_gts},
which provides the required bucket-dependent timing and
coordinates the recycling sequence.
The storage ring operates at \SI{166.6}{MHz} with harmonic number \(h_R=756\), together
with a \SI{499.8}{MHz} third-harmonic RF system for bunch
lengthening, while the booster operates at \SI{499.8}{MHz} with harmonic number
\(h_B=757\)~\cite{zhang:2023:hepsrf,zhang:2026:heps166mhz}.
The 1:3 RF frequency relation, coprime harmonic numbers, and designed
transfer paths define discrete booster dwell times---the intervals during which the recovered bunch circulates in the booster---compatible with same-bucket
return. The shortest such interval that also provides sufficient radiation
damping is approximately \SI{16}{ms}.

High-energy recapture is performed off-axis in the vertical plane, following the Lambertson-septum and vertical-kicker arrangement adopted for storage-ring injection and extraction.
The recovered bunch retains a compact transverse phase-space distribution after pre-extraction excitation~\cite{Duan2021PreKicker} and RTB transport, with simulated projected horizontal and vertical emittances of a few nanometers or less.
Booster simulations accounting for lattice errors and corrections indicate horizontal and vertical dynamic apertures of order 7~mm and 10~mm, respectively,
at the injection straight center at 6~GeV.
Together, these allow the nominal \SI{7}{mm} vertical off-axis injection with sufficient transverse acceptance margin~\cite{duan2026beamrecycling}.
The coherent vertical betatron oscillation following recapture is reduced by synchrotron-radiation damping in the booster, with a transverse damping time of approximately \SI{4.7}{ms} at \SI{6}{GeV}.
The minimum dwell time of approximately 16 ms exceeds three transverse damping times; simulations show that the projected vertical emittance is reduced to below approximately 4 nm, supporting efficient storage-ring reinjection.

The booster thus satisfies the requirements for both acceleration and high-energy accumulation.
Its dynamic aperture accommodates conventional linac-to-booster injection at \SI{500}{MeV} and high-energy recapture at \SI{6}{GeV}.
Its design natural horizontal emittance of approximately \SI{16}{nm}, together with sufficient damping of the residual vertical oscillation, provides the transverse beam quality required for storage-ring reinjection~\cite{peng2020_heps_booster}.
For repeated recycling to progressively build up a high-charge bunch, however, high transmission efficiency in both directions, including extraction, transport, and capture at the downstream ring,
is essential.
The principal RTB acceptance constraint is longitudinal capture in the booster RF bucket,
 whereas the reverse BTR direction faces the much tighter storage-ring injection acceptance.
Additional details on same-bucket synchronization are provided in the Supplemental Material~\cite{supplemental},
while detailed transport, acceptance, and full recycling-chain performance studies are presented in Ref.~\cite{duan2026beamrecycling}.

Beam commissioning proceeded by first establishing the two transfer
directions independently.
Booster extraction and storage-ring capture were commissioned in the
BTR direction, followed by storage-ring bunch extraction and
high-energy booster recapture in the RTB direction.
After optimizing transfer trajectories, pulsed magnets, and
bucket-dependent timing, the two directions were combined under the
same-bucket synchronization condition, experimentally closing the
complete recycling cycle.
An earlier account of the staged commissioning and initial beam-recycling
performance was presented in Ref.~\cite{duan2026ipac_recycling}.

 \begin{figure}[!htbp]
\centering
\includegraphics[width=0.60\textwidth]{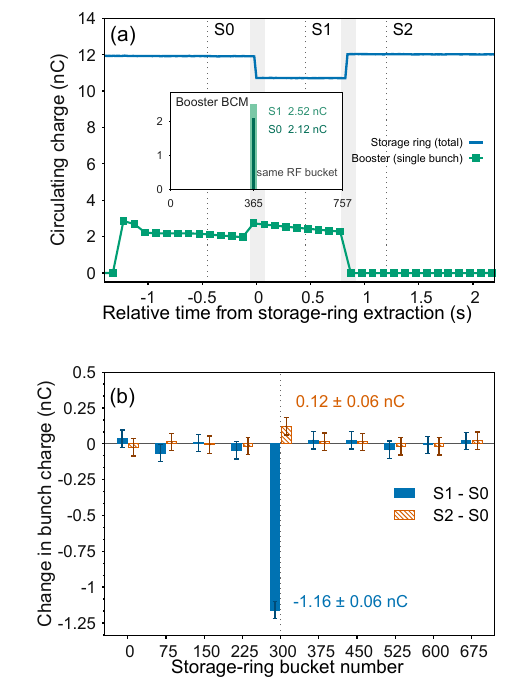}
\caption{
Direct experimental evidence for closure of a beam-recycling cycle.
(a) DCCT-derived charge evolution in the ten-bunch storage ring and the single-bunch booster.
The shaded regions indicate the RTB and BTR transfer events, and S0--S2 denote the stable states used in panel (b).
The inset provides bunch-resolved booster BCM measurements before and after recapture, confirming that the recovered charge is added to the already occupied RF bucket 365.
(b) BCM-resolved changes of storage-ring bunch charges relative to S0.
After RTB transfer and booster recapture (S1), the extracted bucket 300 is depleted;
after BTR reinjection (S2), the same bucket is restored.
The other monitored buckets remain unchanged within the BCM repeatability.
}
\label{fig:firstdemo}
\end{figure}

Figure~\ref{fig:firstdemo} shows a representative closed beam-recycling
cycle obtained during the initial commissioning stage.
At this stage, the storage ring contained 10 uniformly distributed
bunches, while the booster stored a single bunch.
Both rings are equipped with a bunch current monitor (BCM) and a DC
current transformer (DCCT).
In each ring, the BCM resolves the relative charge distribution among
RF buckets, while the DCCT provides the total circulating current.
For multibunch measurements, absolute bucket charges are obtained by scaling the BCM distribution
to the corresponding DCCT current.
Details of the charge reconstruction and measurement uncertainty are
provided in the Supplemental Material~\cite{supplemental}.

\begin{figure}[!htbp]
\centering
\includegraphics[width=0.98\textwidth]{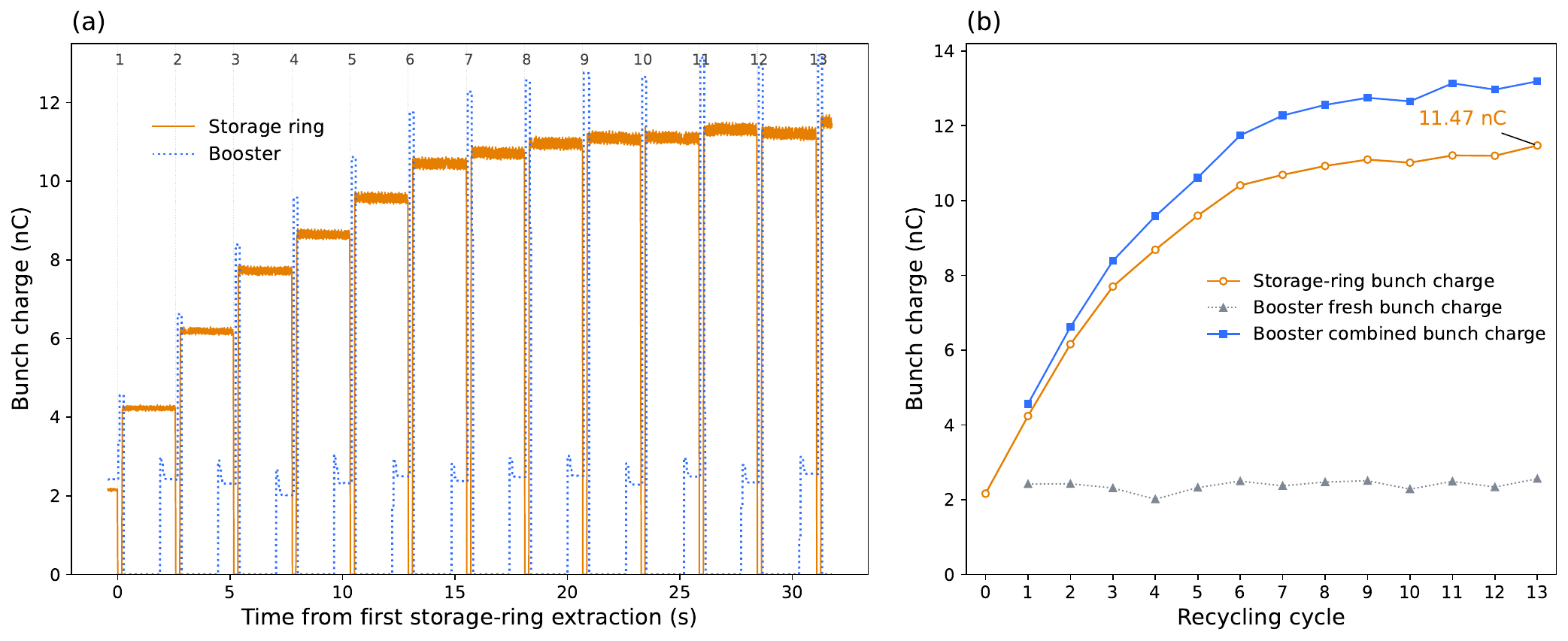}
\caption{
Iterative high-energy charge accumulation by beam recycling in a single storage-ring bucket.
(a) Storage-ring and booster bunch charges during successive recycling cycles; the numbers indicate the cycle index.
(b) Cycle-by-cycle evolution of the bunch charges over 13 recycling cycles; cycle 0 denotes the initial storage-ring bunch charge before the first recycling cycle.
The storage-ring bunch charge increases from 2.17~nC to 11.47~nC, while the fresh booster bunch charge remains approximately constant and the combined booster bunch
charge increases with the recovered storage-ring charge.
}
\label{fig:accumulation}
\end{figure}

As shown in Fig.~\ref{fig:firstdemo}, before extraction,
storage-ring bucket 300 contained a \SI{1.16}{nC} bunch, while booster
RF bucket 365 stored a freshly accelerated \SI{2.12}{nC} bunch at
\SI{6}{GeV}. Following RTB transfer, storage-ring bucket 300 was
depleted, indicating extraction of the selected bunch. At the same
time, the storage-ring beam current decreased while the booster bunch charge
increased to \SI{2.52}{nC}, confirming the corresponding exchange of
beam charge between the two rings. The booster BCM inset further shows
that only RF bucket 365 was populated both before and after recapture.
The recovered bunch was therefore recaptured into the RF bucket
already occupied by the freshly accelerated bunch, rather than into
a different bucket.
The combined bunch subsequently remained in the booster for
approximately \SI{0.84}{s}.
For this first demonstration, the dwell time was deliberately extended
well beyond the damping requirement so that the successive stages of
the recycling cycle could be clearly resolved by the BCM and DCCT
diagnostics.
After BTR transfer, the
original storage-ring bucket was refilled to \SI{1.28}{nC},
corresponding to a net replenishment of \SI{0.12(6)}{nC}, where the
quoted uncertainty represents the repeatability of the BCM
charge-difference measurement.

The storage-ring BCM identifies the extracted and refilled bucket,
while the booster BCM verifies recapture into the RF bucket already
occupied by the freshly accelerated bunch.
Independently, the DCCTs confirm the corresponding exchange
of total beam charge between the two rings.
Together, these complementary measurements provide direct experimental
evidence for closure of the beam-recycling cycle in this initial, unoptimized demonstration.

Following optimization of the directional transmission efficiencies,
repeated beam-recycling cycles were used to demonstrate iterative
charge accumulation.
For this single-bunch experiment, the bunch charges in both the storage
ring and booster were obtained from DCCT measurements.
Figure~\ref{fig:accumulation}(a) shows the corresponding bunch-charge evolution during successive recycling cycles,
separated by approximately \SI{2.6}{s}. In each cycle, the freshly injected booster bunch experiences some charge loss during injection
and acceleration to \SI{6}{GeV}. Its charge then increases sharply upon recapture of the extracted storage-ring bunch.
 The combined bunch remains in the booster for approximately \SI{0.2}{s} before being reinjected into the storage ring.

The cycle-resolved measurements in Fig.~\ref{fig:accumulation}(b) quantify the charge buildup.
Starting from \SI{2.17}{nC}, the storage-ring bunch charge increases through successive recycling cycles and reaches \SI{11.47}{nC} after 13 cycles, subsequently remaining near this level.
This corresponds to approximately 80\% of the \SI{14.4}{nC} bunch charge specified for the HEPS timing mode.
Meanwhile, the fresh booster bunch charge remains approximately constant, whereas the combined booster bunch charge increases with the recovered storage-ring charge.

The measured RTB transmission efficiency decreases from approximately 99\% at low bunch charge to 93--95\% at higher charges,
while the BTR efficiency is systematically lower and decreases more strongly, from approximately 93\% to 85--87\%.
As the stored charge increases, imperfect transmission produces increasing recycling losses, progressively
reducing the net charge gain until these losses balance the effective fresh-charge contribution.
The lower BTR efficiency therefore constitutes the dominant measured limitation to further charge
buildup under the present operating conditions.
Further increases toward the design bunch charge can be achieved by improving the transmission efficiencies,
particularly in the BTR direction, and increasing the fresh booster bunch charge.
Detailed efficiency measurements and a simplified charge-accumulation model are provided in the End Matter.

\begin{figure}[!htbp]
\centering
\includegraphics[width=0.70\textwidth]{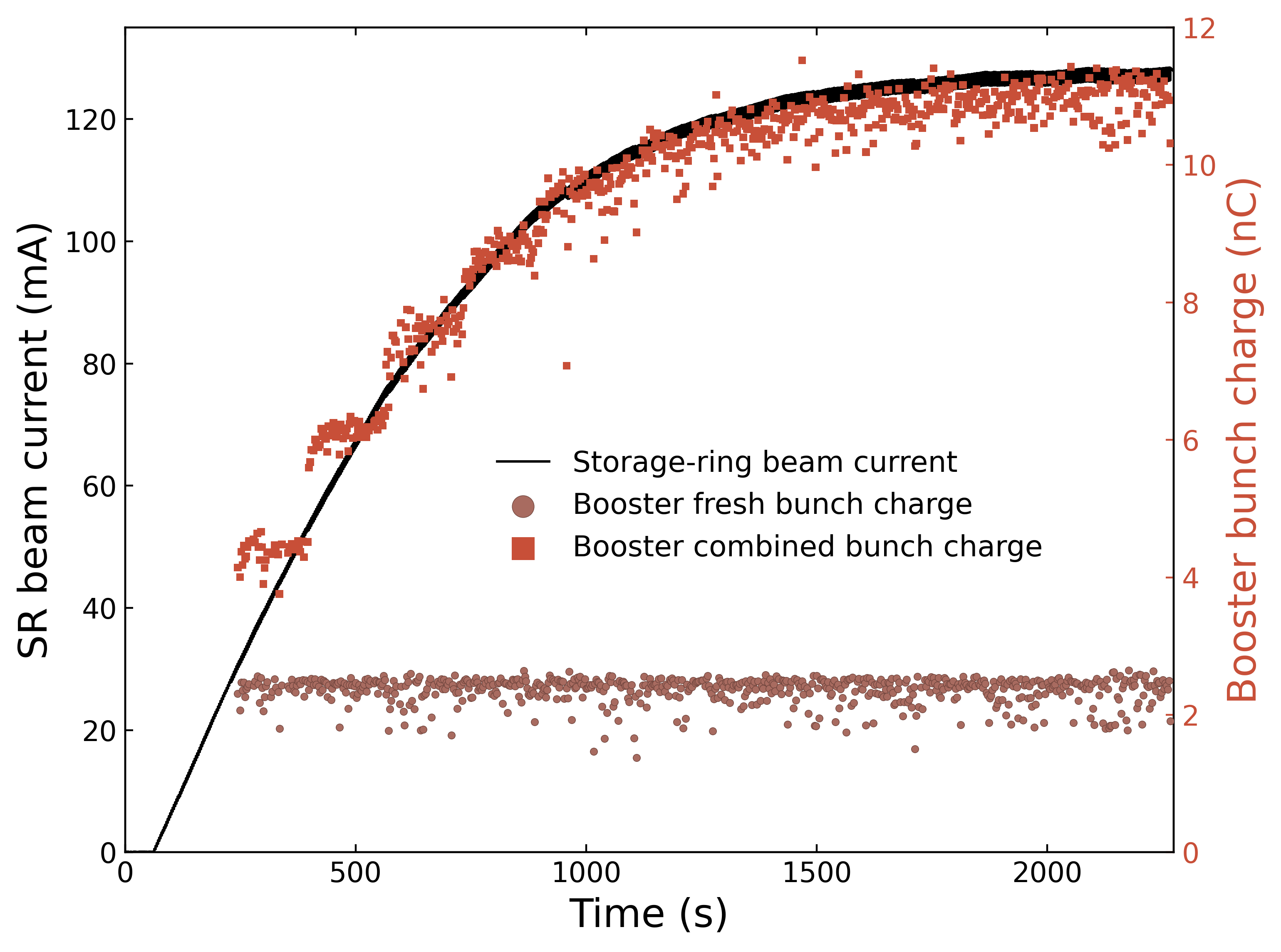}
\caption{
Multi-bunch beam recycling in the 63-bunch HEPS timing-mode
filling pattern, with the storage-ring third-harmonic RF system operated for
bunch lengthening.
The storage-ring beam current is shown together with the fresh and
combined booster bunch charges during repeated recycling.
A lowest-charge-first strategy was adopted, in which the storage-ring
bucket with the lowest measured charge was selected for the next
recycling cycle.
The storage-ring beam current reaches approximately \SI{128}{mA}, corresponding
to an average bunch charge of about \SI{9.2}{nC}.
}
\label{fig:scalability}
\end{figure}

As shown in Fig.~\ref{fig:scalability}, the scheme was subsequently
extended to the 63-bunch filling pattern, with the
storage-ring third-harmonic RF system operated for bunch lengthening.
A lowest-charge-first strategy was adopted to preferentially replenish
the least populated bucket. Repeated recycling increased the storage-ring beam
current to \SI{128}{mA}, corresponding to an average bunch charge of
approximately \SI{9.2}{nC}.
Throughout the buildup, the fresh booster bunch charge remained
approximately constant, while the combined booster bunch charge
increased with the recovered charge.
This confirms that the current growth results from repeated recovery
and accumulation rather than from increasing the injector charge.
The attainable average bunch charge in
multi-bunch operation is also influenced by storage-ring beam losses
and the operating conditions during the extended accumulation process.
The result demonstrates scalability of the recycling mechanism from a
single bucket to the 63-bunch filling pattern.

The demonstrated architecture transforms bunch-by-bunch swap-out from
 a one-way replacement process into a closed beam-recycling cycle.
By integrating acceleration and high-energy charge accumulation in the
full-energy booster, bunch charge can be built up iteratively outside
the storage ring, without requiring a dedicated full-energy accumulator ring.
The demonstrated single-bunch accumulation and its extension to a
63-bunch filling pattern show that this principle remains effective
 from individual-bucket recycling to multi-bunch operation.
By enabling high-charge swap-out injection, booster-based beam recycling provides greater freedom for ultralow-emittance lattice optimization
toward higher-brightness light sources, while supporting high-photon-flux timing modes for time-resolved X-ray experiments.

\section*{Acknowledgments}
This work was supported by High Energy Photon Source (HEPS), a
major national science and technology infrastructure, the National
Natural Science Foundation of China (NSFC, 12275284, 12375149, 12675189) and
the National Key R\&D Program of China (Grant No. 2022YFA1603401).

\FloatBarrier
\section*{End Matter}
\phantomsection\addcontentsline{toc}{section}{End Matter}

\paragraph{Machine parameters.---}
The key parameters of HEPS relevant for the beam recycling scheme are summarized in Table~\ref{tab:machine_parameters}.
\begin{table}[!htb]
\caption{\label{tab:machine_parameters}
Key parameters of the HEPS storage ring and booster.
}
\centering
\renewcommand{\arraystretch}{1.18}
\begin{tabular}{lcc}
\toprule
Parameter & Storage ring & Booster \\
\midrule
Beam energy (GeV)             & 6      & 0.5--6 \\
Circumference (m)             & 1360.39997 & 454.06648 \\
Fundamental RF frequency (MHz)            & 166.6  & 499.8 \\
Harmonic number               & 756    & 757 \\
\shortstack[l]{Natural horizontal emittance at \SI{6}{GeV}\\(nm$\cdot$rad)}
                              & 0.0348 & 16 \\
Vertical damping time at \SI{6}{GeV} (ms)  & ---    & 4.7 \\
Vertical damping time at \SI{500}{MeV} (s)  & ---    & 8.1 \\
\bottomrule
\end{tabular}

\end{table}

\paragraph{Directional transmission efficiencies.---}
The cycle-resolved charge measurements in Fig.~3 of the main text
allow the effective transmission efficiencies of the two recycling
directions to be evaluated directly. We define the ring-to-booster
(RTB) transmission efficiency as
\begin{equation}
\eta_{\rm RTB}
=
\frac{Q_{\rm B,combined}-Q_{\rm B,fresh}}
     {Q_{\rm SR,before}},
\label{eq:eta_RTB}
\end{equation}
where \(Q_{\rm SR,before}\) is the storage-ring bunch charge before
extraction,
and $Q_{\mathrm{B,fresh}}$ and $Q_{\mathrm{B,combined}}$ are the booster bunch charges measured in stable windows before recapture and before subsequent extraction, respectively.
Similarly, the
booster-to-ring (BTR) transmission efficiency is defined as
\begin{equation}
\eta_{\rm BTR}
=
\frac{Q_{\rm SR,after}}
     {Q_{\rm B,extracted}},
\label{eq:eta_BTR}
\end{equation}
where $Q_{\mathrm{SR,after}}$ is the storage-ring bunch charge after reinjection and $Q_{\mathrm{B,extracted}}$ is the booster charge extracted during the BTR event,
determined from the difference between the pre-extraction charge and the post-extraction baseline.

These quantities represent effective end-to-end directional transmission
efficiencies.
Each therefore includes extraction from the upstream
ring, transport through the corresponding transfer line, and capture
in the downstream ring.
The BTR estimate largely excludes charge loss during the booster dwell time, whereas the RTB estimate may include a contribution from booster charge loss between the two measurement windows.
A check of the booster-charge drift indicates an associated efficiency variation of less than 0.35 percentage points over the measured cycles.
Varying the charge-sampling window changes the estimated efficiency by at most approximately 0.6 percentage points.
These effects are substantially smaller than the observed charge-dependent decrease in RTB efficiency.

\begin{figure}[!htbp]
\centering
\includegraphics[width=0.72\textwidth]{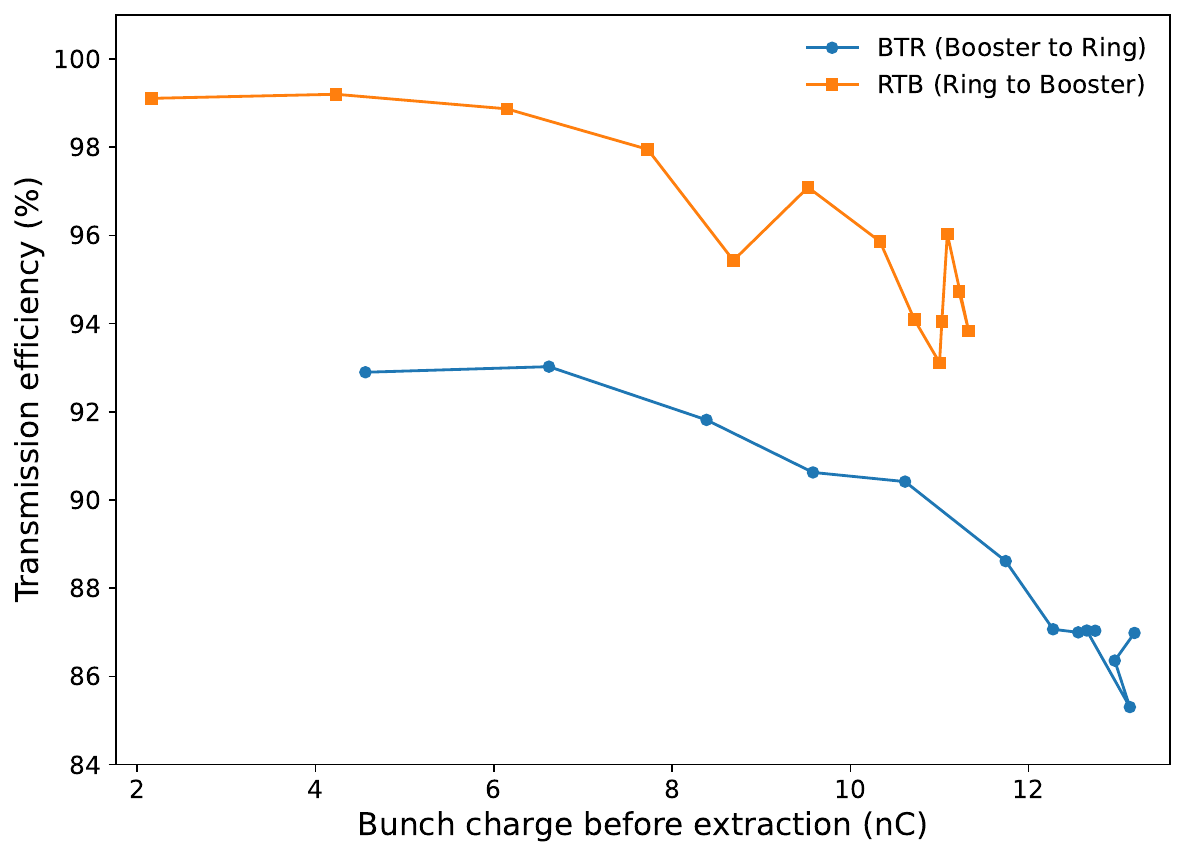}
\caption{
Directional transmission efficiencies derived from the repeated
single-bunch recycling measurement in Fig.~3 of the main text.
The RTB efficiency is plotted against the storage-ring bunch charge
before extraction, whereas the BTR efficiency is plotted against the
combined booster bunch charge before extraction.
}
\label{fig:directional_efficiency}
\end{figure}

Figure~\ref{fig:directional_efficiency} shows the efficiencies obtained
from the single-bunch recycling measurement as shown in Fig.~3. Each efficiency is plotted
against the bunch charge immediately before the corresponding
extraction: \(Q_{\rm SR,before}\) for RTB and \(Q_{\rm B,combined}\)
for BTR.
The RTB efficiency remains relatively high over the measured charge range,
whereas the BTR efficiency is systematically lower and decreases more strongly with increasing bunch charge.
The physical origin of the charge-dependent BTR losses remains under investigation.

\paragraph{Charge accumulation model.---}

The observed charge buildup can be understood from the balance between fresh charge supplied in each cycle and losses in the two recycling directions.

Let \(Q_n\) denote the storage-ring bunch charge after the \(n\)th
recycling cycle, and let \(Q_f\) denote the freshly accelerated booster
bunch charge before high-energy recapture. The storage-ring bunch is
recovered in the booster with an effective RTB transmission efficiency
\(\eta_{\rm RTB}\), combined with the fresh charge, and then returned
to the storage ring with an effective BTR transmission efficiency
\(\eta_{\rm BTR}\). If the directional efficiencies are approximated
as constant over the charge range considered, the bunch charge evolves
according to
\begin{equation}
Q_{n+1}
=
\eta_{\rm BTR}
\left(
\eta_{\rm RTB}Q_n + Q_f
\right).
\label{eq:accumulation}
\end{equation}
Equation~(\ref{eq:accumulation}) can equivalently be written as
\begin{equation}
Q_{n+1}-Q_n
=
\eta_{\rm BTR}Q_f
-
\left(1-\eta_{\rm RTB}\eta_{\rm BTR}\right)Q_n .
\label{eq:charge_increment}
\end{equation}
The first term is the effective fresh-charge contribution returned to
the storage ring in each cycle, while the second is the loss of
previously stored charge during one complete recycling cycle.
The net increment vanishes when these two terms balance.

For constant \(\eta_{\rm RTB}\), \(\eta_{\rm BTR}\), and \(Q_f\),
the steady-state solution of Eq.~(\ref{eq:accumulation}) is obtained
by setting \(Q_{n+1}=Q_n=Q_{\rm sat}\):
\begin{equation}
Q_{\rm sat}
=
\frac{\eta_{\rm BTR}Q_f}
     {1-\eta_{\rm RTB}\eta_{\rm BTR}}.
\label{eq:saturation}
\end{equation}
The product \(\eta_{\rm RTB}\eta_{\rm BTR}\) represents the fraction
of the previously stored charge retained after one complete recycling
cycle, determining the sensitivity of $Q_{\rm sat}$ to the directional
efficiency.

\begin{figure}[!htbp]
\centering
\includegraphics[width=0.72\textwidth]{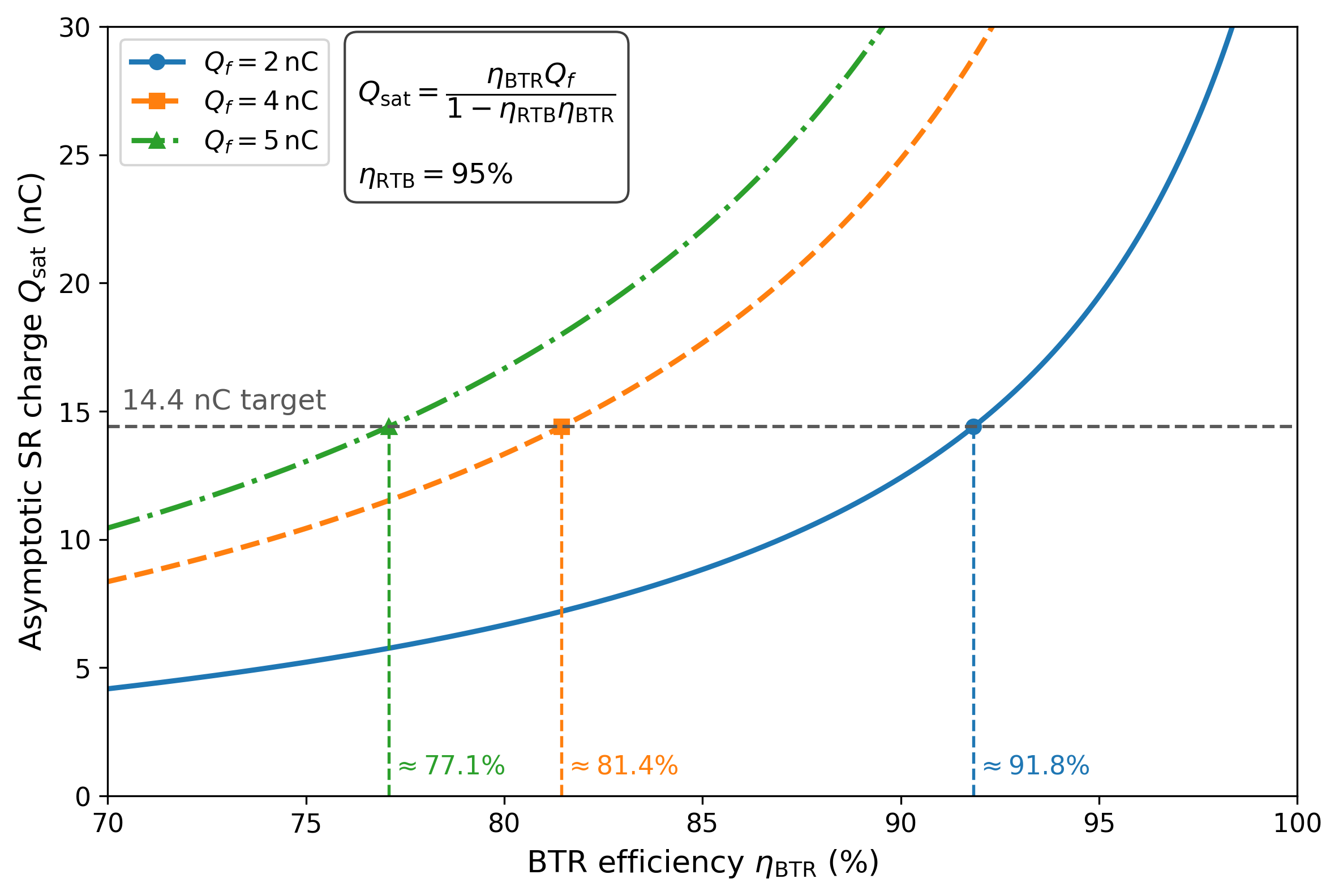}
\caption{
Asymptotic storage-ring bunch charge \(Q_{\rm sat}\) from the constant-efficiency model of
Eq.~(\ref{eq:saturation}) as a function of the effective BTR
transmission efficiency for fresh booster bunch charges
\(Q_f=2\), 4, and \SI{5}{nC}, assuming
\(\eta_{\rm RTB}=95\%\).
The horizontal dashed line marks the \SI{14.4}{nC} design bunch charge
of the HEPS timing mode. The vertical dashed lines indicate the BTR
efficiencies required to reach this target for the three assumed
fresh-charge values.
}
\label{fig:accumulation_model}
\end{figure}

Figure~\ref{fig:accumulation_model} illustrates this dependence for
representative fresh charges of \(Q_f=2\), 4, and \SI{5}{nC}, assuming
\(\eta_{\rm RTB}=95\%\), representative of the RTB efficiency in the
high-charge region of Fig.~\ref{fig:directional_efficiency}.
The horizontal dashed line marks the \SI{14.4}{nC} design bunch charge
of the HEPS timing mode. For the assumed RTB efficiency, the model
gives the BTR efficiencies required to reach this target as
\(\eta_{\rm BTR}=91.8\%\), \(81.4\%\), and \(77.1\%\) for
\(Q_f=2\), 4, and \SI{5}{nC}, respectively.
Increasing the fresh charge therefore reduces the BTR efficiency
required to reach a given storage-ring bunch charge.

Because the measured directional transmission efficiencies depend on bunch charge (Fig.~5), the constant-efficiency model is intended to illustrate the dependence of the attainable charge on the fresh charge and transmission efficiencies, rather than to quantitatively reproduce the measured saturation level in Fig.~3.

\FloatBarrier
\clearpage
\phantomsection
\addcontentsline{toc}{section}{References}
\makeatletter
\immediate\write\@auxout{\string\citation{apsrev42Control}}
\makeatother
\bibliographystyle{apsrev4-2}
\bibliography{heps_swapout_refs}

\clearpage
\section*{Supplemental Material}
\phantomsection\label{sec:supplemental}
\addcontentsline{toc}{section}{Supplemental Material}
\setcounter{section}{0}
\setcounter{subsection}{0}
\setcounter{equation}{0}
\setcounter{figure}{0}
\setcounter{table}{0}
\renewcommand{\thesection}{S\arabic{section}}
\renewcommand{\thesubsection}{\thesection.\arabic{subsection}}
\renewcommand{\theequation}{S\arabic{equation}}
\renewcommand{\thefigure}{S\arabic{figure}}
\renewcommand{\thetable}{S\arabic{table}}
\renewcommand{\theHsection}{supp.\arabic{section}}
\renewcommand{\theHequation}{supp.\arabic{equation}}
\renewcommand{\theHfigure}{supp.\arabic{figure}}
\renewcommand{\theHtable}{supp.\arabic{table}}

\section{Same-bucket synchronization}

Beam recycling requires the recovered bunch to return to the original
storage-ring RF bucket from which it was extracted. As described in
the main text, the storage-ring and booster RF systems are synchronized
to a common \SI{166.6}{MHz} master clock, with a 1:3 RF frequency
relation and coprime harmonic numbers \(h_R=756\) and \(h_B=757\).

Let the interval between extraction and reinjection correspond to
\(M\) storage-ring revolutions, while the recycled bunch completes
\(N\) turns in the booster. Denoting by \(\Delta s\) the fixed net
path-length difference associated with the recycling trajectory, the
same-bucket return condition can be written as
\begin{equation}
M C_R-N C_B=\Delta s ,
\label{sm:eq:synchronization}
\end{equation}
where \(C_R\) and \(C_B\) are the storage-ring and booster
circumferences, respectively. For the HEPS ring circumferences and designed recycling-path geometry,
 Eq.~(\ref{sm:eq:synchronization}) admits
discrete integer solutions for \(M\) and \(N\), corresponding to
discrete booster dwell times compatible with same-bucket return.
The shortest corresponding dwell time that also exceeds three
transverse radiation-damping times is approximately \SI{16}{ms}.
Further details of the synchronization design and bucket-pairing
scheme are given in Ref.~\cite{duan2026beamrecycling}.

Longer dwell times were intentionally used during commissioning.
Approximately \SI{0.84}{s} was used for the initial closed-cycle
demonstration to provide clear temporal separation between successive
stages in the BCM and DCCT measurements, whereas approximately
\SI{0.2}{s} was typically used in the subsequent high-charge recycling
measurements. These values were commissioning settings rather than
intrinsic requirements of the recycling scheme.

\section{Charge measurement and uncertainty evaluation}

\subsection{Charge reconstruction from BCM and DCCT measurements}

Both the storage ring and booster are equipped with a bunch current
monitor (BCM) and a dc current transformer (DCCT). In each ring, the
BCM provides the relative charge distribution among RF buckets, while
the corresponding DCCT provides the absolute scale of the circulating current.
The charge assigned to the \(i\)th RF bucket is reconstructed as
\begin{equation}
Q_i=
\frac{I_i^{\rm BCM}}
{\sum_j I_j^{\rm BCM}}
\frac{I_{\rm DCCT}}{f_{\rm rev}},
\label{sm:eq:charge_reconstruction}
\end{equation}
where \(f_{\rm rev}\) is the revolution frequency of the corresponding
ring.

This normalization combines the bunch-resolved relative information from the BCM with the absolute current scale of the DCCT.
 Consequently, the absolute scale
of the reconstructed bunch charge is set by the DCCT calibration,
whereas bucket-to-bucket charge comparisons are primarily determined
by the BCM repeatability.

For the single-bunch booster measurements in Fig.~\ref{fig:firstdemo}(a) of the main
text, the bunch charge is obtained directly from the booster DCCT
because only one bunch is circulating.
The booster BCM independently identifies the occupied RF bucket and verifies that the extracted
storage-ring charge is recaptured into the booster RF bucket already occupied by the fresh bunch.

The BCM signals were acquired with multi-turn averaging. Readouts
during beam-transfer transients were excluded, and quantitative
comparisons were based on stable pre- and post-transition windows.
The storage-ring and booster DCCTs were independently calibrated over
their respective operating ranges. Their calibration-fit residuals
and measured RMS resolutions are summarized in
Table~\ref{sm:tab:diagnostics}.

\subsection{Uncertainty of Fig.~\ref{fig:firstdemo}}

Figure~\ref{fig:firstdemo}(b) of the main text compares the reconstructed storage-ring
bucket charges in three stable machine states, S0--S2, before and
after the recycling transitions. The uncertainty was evaluated from
the non-target storage-ring buckets, whose charges are expected to
remain unchanged across these transitions.

Using 286 bucket-frame readings from stable measurement windows over
four independent recycling cycles, the pooled standard deviation of a
single reconstructed bucket-charge readout was determined to be
\begin{equation}
\sigma_{\rm BCM}\approx \SI{0.04}{nC}.
\label{sm:eq:bcm_repeatability}
\end{equation}
Assuming approximately uncorrelated short-term readback fluctuations between the
two stable states, the repeatability of a charge difference between two stable states is
therefore estimated as
\begin{equation}
\sigma_{\Delta Q}
=
\sqrt{2}\sigma_{\rm BCM}
\approx
\SI{0.06}{nC}.
\label{sm:eq:bcm_difference_uncertainty}
\end{equation}
The resulting \SI{0.06}{nC} uncertainty characterizes the repeatability
of a bucket-charge difference under the measurement conditions of
Fig.~\ref{fig:firstdemo}; it does not represent the absolute calibration uncertainty of
the reconstructed bunch charge.

Slow BCM drift, bucket-response nonuniformity, and DCCT scale
systematics primarily affect
the absolute charge scale or introduce
common-mode variations. They cannot reproduce the localized
bucket-selective depletion and restoration observed in Fig.~\ref{fig:firstdemo}(b),
whose magnitude exceeds the measured BCM repeatability.

The storage-ring and booster DCCTs use independent acquisition
systems. A fixed acquisition-latency offset, determined from repeated
beam-transfer events, was corrected when aligning the time traces in
Fig.~\ref{fig:firstdemo}(a).

\subsection{Charge measurement in Fig.~\ref{fig:accumulation}}

For the repeated single-bunch recycling measurements shown in Fig.~\ref{fig:accumulation}
of the main text, the storage ring contained a single bunch. Its bunch
charge was therefore obtained directly from the storage-ring DCCT as
\begin{equation}
Q=\frac{I_{\rm DCCT}}{f_{\rm rev}}.
\end{equation}
The fresh and combined booster bunch charges were obtained analogously
from the booster DCCT because the booster also contained a single
circulating bunch at the corresponding measurement stages.

For the storage-ring measurements, multiple DCCT samples within the
stable post-reinjection windows provide a direct estimate of the
short-term readback fluctuations. The corresponding stable intervals
for the fresh and combined booster bunches are substantially shorter,
however, and contain fewer DCCT samples.
Because the available stable-window statistics differ substantially
between the storage-ring and booster measurements, no common
point-by-point statistical uncertainty is assigned to the three charge
series in Fig.~\ref{fig:accumulation}. The independently characterized DCCT performance is
summarized in Table~\ref{sm:tab:diagnostics}.

\begin{table}[!htbp]
\small
\caption{
DCCT calibration performance and measured RMS resolution for the
storage ring and booster.
}
\label{sm:tab:diagnostics}
\centering
\renewcommand{\arraystretch}{1.05}
\begin{tabular}{lc}
\toprule
Quantity & Value \\
\midrule
SR DCCT calibration-fit residual
    & $\sim 10^{-5}$ full scale \\
Booster DCCT calibration-fit residual
    & $\sim 10^{-4}$ full scale \\
SR DCCT RMS resolution
    & \SI{0.63}{\micro\ampere} at \SI{100}{\milli\ampere} \\
Booster DCCT RMS resolution
    & \SI{0.45}{\micro\ampere} at \SI{5}{\milli\ampere} \\
\bottomrule
\end{tabular}

\end{table}

\end{document}